# Beyond Behavioral Similarity: Decision-Centered Evaluation of Student Simulation

**Xianghui MENG, Yujing ZHANG, Jionghao LIN***
*The University of Hong Kong, Hong Kong SAR, China*
*jionghao@hku.hk

**Abstract:** Student simulation can support learning-by-teaching, instructional strategy testing, and the pre-deployment evaluation of learning systems. However, measures such as response-prediction accuracy and behavioral similarity do not show whether simulated interactions preserve student-level decisions, which is important because these decisions can determine which students receive limited instructional support. We introduce decision-centered validity, a framework that applies the same predefined decision rule to each student’s observed interaction continuation and simulated continuation, then assesses agreement between the resulting decisions. The framework examines four decisions commonly made by personalized learning systems: allocating limited instructional support, selecting follow-up activities after incorrect responses, identifying inactive students for re-engagement, and determining readiness to advance. We evaluate nine student-simulation approaches, including Markov, regression, self-attention, transformer, knowledge-tracing, diffusion, and agent-based methods, across OULAD, EdNet KT3, and ASSISTments. This produces 27 primary study settings, each pairing one simulation approach with one dataset. For support allocation, even the best-performing approach showed almost no agreement with the student rankings derived from observed interactions. As a validation check, we replaced each simulated continuation with the corresponding observed continuation, which produced perfect agreement. This shows that the low agreement resulted from differences in the simulated interactions rather than from an unattainable evaluation criterion. Re-engagement and readiness results further showed that high overall agreement could occur when one outcome category dominated the data, even when the simulator did not reliably identify which individual students should be re-engaged or allowed to advance. None of the 27 study settings satisfied all applicable behavioral and decision criteria. Therefore, before a student simulator is used to evaluate support, re-engagement, or progression rules, it should be tested to determine whether it selects the same students and produces the same decisions as the observed interaction data.

## 1. Introduction

Student simulation can support learning-by-teaching activities, test instructional strategies, and evaluate learning systems before they are used with real students. A student simulator generates artificial interaction sequences that represent how students may respond to learning activities (Scarlatos et al., 2026; Song et al., 2026). These simulated interactions can be used when collecting additional student data is costly, time-consuming, or impractical. Recent studies have also explored large language models and generative agents as simulated students, expanding the range of possible approaches to student simulation (Scarlatos et al., 2026; Gao et al., 2025; Song et al., 2026; Weitekamp et al., 2025). One important use of student simulation is to evaluate decision rules that may affect individual students. Learning systems may need to determine which students should receive additional instructional support, which activity should follow an incorrect response, whether an inactive student should be re-engaged, and whether a student is ready to advance (Corbett & Anderson, 1994; Piech et al., 2015). These four decisions represent common functions of personalized learning systems: allocating support, adapting instruction, promoting engagement, and managing learning progression. Simulated data may allow these decision rules to be evaluated before they are applied to real students.

Most existing evaluations assess whether simulated activity resembles observed behavior, including action distributions, session patterns, correctness rates, and learning trajectories (Gao et al., 2025; Käser & Alexandron, 2024; Song et al., 2026). These measures indicate whether the simulation appears behaviorally realistic, but they do not show whether it preserves decisions about the same students. A simulator may reproduce overall behavioral patterns while changing which students are identified as needing support, which follow-up activities are selected, or which students are considered ready to advance. This matters because even small changes in student rankings or classifications may affect who receives instructional assistance or opportunities to progress. We therefore introduce decision-centered validity, defined as the extent to which applying the same fixed decision rule to an observed interaction sequence and its simulated continuation produces consistent decisions about the same student. For example, if a decision rule selects the highest-risk students for additional support, decision-centered validity examines whether the same students are selected when simulated interactions replace their observed continuation. This approach evaluates a simulator in relation to its intended use rather than assuming that general behavioral similarity is sufficient.

Decision-centered validity also distinguishes disagreement from non-identifiability. Decision disagreement occurs when the observed and simulated interaction sequences provide enough information for comparison but produce different decisions. Non-identifiability occurs when the observed data do not contain enough variation to evaluate the decision. For example, if every observed response after an error leads to the same follow-up activity, the data cannot determine whether alternative routes would produce better outcomes. This distinction prevents the absence of evaluable evidence from being incorrectly treated as either agreement or failure. The study addresses the following **R**esearch **Q**uestions (**RQ**s):

**RQ1:** To what extent does behavioral similarity correspond to agreement in support-allocation decisions?

**RQ2:** How do decision agreement and empirical identifiability vary across decision types, datasets, and simulator families?

**RQ3:** When behavioral checks and identifiable decision tests are considered together, do any tested dataset and simulator combinations satisfy the predefined criteria for decision-centered validity?

Our study makes three contributions. *First*, it introduces decision-centered validity as a use-specific approach to student-simulator evaluation, drawing on argument-based validity, which requires evidence to support the interpretations and actions derived from model outputs (American Educational Research Association et al., 2014; Kane, 2013). *Second*, it presents an evaluation framework that combines four student-level decision tests, behavioral checks, explicit applicability and identifiability conditions, predefined criteria, and three readiness tiers. *Third*, it applies the framework to nine simulator families across OULAD, EdNet KT3, and ASSISTments, with exact identity controls and secondary language-model analyses. None of the 27 primary dataset and simulator combinations reached the highest readiness tier, with support-allocation agreement emerging as the main limitation. Overall, the framework provides a practical basis for determining which uses of student simulation are supported by evidence and which remain unsupported or cannot be evaluated using the available data.

## 2. Related Work

Student simulators build on a long tradition of student modeling. Bayesian Knowledge Tracing represents skill mastery as a latent state that is updated after each practice response (Badrinath & Pardos, 2025; Corbett & Anderson, 1994). Later knowledge-tracing models use recurrent networks, self-attention, and contextual representations to model learning histories and predict subsequent performance (Badrinath & Pardos, 2025; Ghosh et al., 2020; Pandey & Karypis, 2019; Piech et al., 2015). A related line of work generates complete sequences of student behavior through rule-based models, planning agents, and large language model based students (Gao et al., 2025; Matsuda et al., 2010; Rafferty et al., 2016; Weitekamp et al., 2025). These systems are commonly evaluated through next-action prediction, similarity between observed and generated action distributions, and the realism of simulated learning curves. Such measures indicate whether simulated behavior appears plausible, but they do not establish whether the simulation is suitable for a particular downstream decision (Käser & Alexandron, 2024).

A related area of research examines how a proposed decision rule would perform using previously collected interaction data. Common approaches include inverse propensity weighting (Bottou et al., 2013), doubly robust estimation (Dudík et al., 2011; Jiang & Li, 2016; Thomas & Brunskill, 2016), and offline reinforcement learning (Levine et al., 2020). In education, historical interaction logs have been used for offline evaluation of instructional policies and educational games (Mandel et al., 2014). The present study addresses a different question. It does not estimate the value of a new strategy or optimize a decision rule. Instead, it applies the same fixed rule to observed and simulated student continuations and asks whether the resulting decisions about individual students remain the same. In this setting, the simulator acts as a substitute for missing continuation data, and its validity depends on whether that substitution preserves the signals required by the decision rule.

This use-specific view is consistent with argument-based validity, which holds that evidence should support the particular interpretations and actions derived from a model's output rather than only its aggregate accuracy (American Educational Research Association et al., 2014; Kane, 2013). It also aligns with work on algorithmic auditing and fairness, which shows that aggregate performance can conceal errors in decisions about individual people, including which students are identified as needing support (Barocas et al., 2023; Hu & Rangwala, 2020; Mehrabi et al., 2021). Decision-centered validity connects these perspectives by evaluating behavioral similarity, student-level decision agreement, empirical identifiability, and readiness within one protocol. This links behavioral similarity to the specific decision a simulator is intended to support.

## 3. Method

Figure 1 summarizes the decision-centered validity workflow in four parts. First, the **Problem Setup** divides each student trajectory into a recorded interaction prefix and a held-out observed continuation; the nine primary simulators are fitted on training students only, and at evaluation time each simulator receives only the test student’s prefix and generates a structured 100-event continuation. Second, the **Behavioral Realism Checks** compare the observed and simulated continuations in terms of persistence, session structure, learning trajectory, and post-error support behavior wherever the required signals are available. Third, the **Decision-centered Probes** apply the same fixed platform decision procedures separately to the observed and simulated continuations to compare support allocation, post-error routing, re-engagement, and readiness to advance. Finally, the **Gate Decision and Readiness Tier** compares the applicable and empirically identifiable results with predefined criteria to assign Tier 2, Tier 1, or Tier 0; when the observed logs lack the action or outcome variation needed for evaluation, the corresponding probe is reported as non-identifiable rather than as a pass or failure.

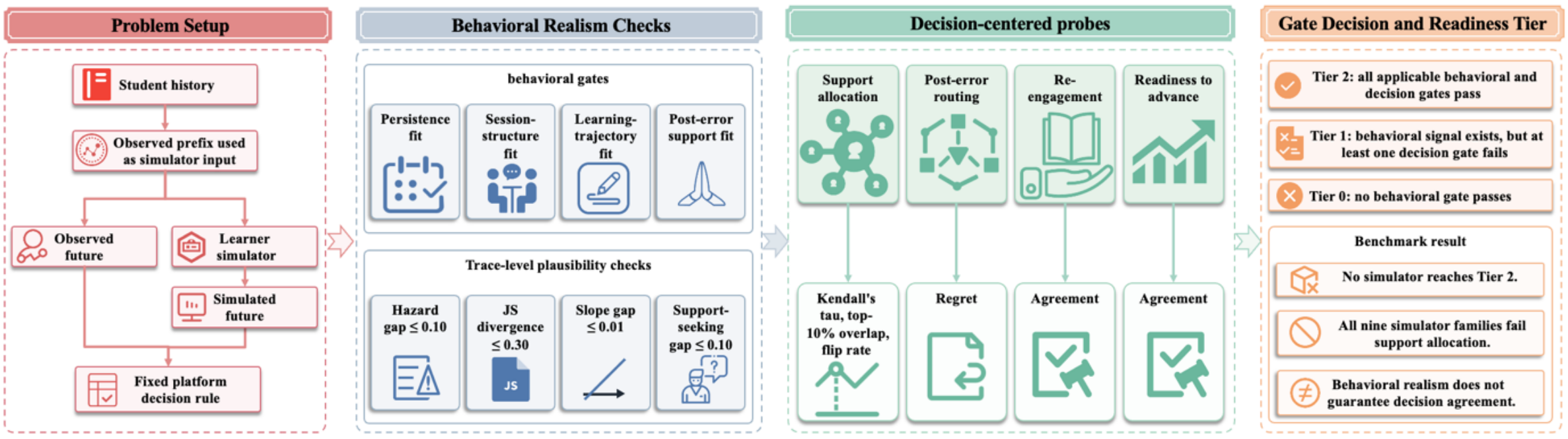

*Figure 1.* Decision-centered validity workflow.

### *3.1 Datasets and Splits*

We evaluate the decision-centered validity workflow using three public student interaction datasets. (1) OULAD records visits to course sections in a virtual learning environment, together with the day of each visit (Kuzilek et al., 2017). (2) EdNet KT3 contains question responses and other learning events from an online English preparation platform (Choi et al., 2020). (3) ASSISTments dataset contains mathematics practice attempts, including the relevant item or skill and whether the response was correct (Feng et al., 2009). Users with fewer than 10 events are excluded before splitting to avoid degenerate trajectories. The remaining students are divided into training and test sets at the student level using a fixed random seed. For each OULAD test student, the recorded interaction prefix contains events from the first 21 days; for EdNet KT3 and ASSISTments, it contains the first 20 events in temporal order. The remaining recorded events form the held-out observed continuation. Simulators receive only the prefix and generate a continuation of 100 events; the held-out continuation is reserved for evaluation. Table 1 summarizes the resulting datasets.

Table 1. *Dataset Summary After Filtering Students With Fewer Than 10 Events and Applying Student-Level Train-Test Splitting*

| Dataset | Total students | Total events | Train | Test | Unique items | Distinct event categories |
| --- | --- | --- | --- | --- | --- | --- |
| OULAD | 25,123 | 10,651,007 | 20,142 | 4,981 | 6,268 | 20 |
| EdNet KT3 | 7,506 | 2,393,947 | 5,957 | 1,549 | 29,289 | 7 |
| ASSISTments | 3,244 | 520,940 | 2,605 | 639 | 26,635 | 1 |

*Note.* Distinct event categories is the number of canonical activity labels retained after preprocessing and excludes item, question, and skill identifiers.

## *3.2 Simulator Families*

The nine primary simulator families use parameter estimation, supervised learning, or rule-based configuration rather than natural-language prompting. All parameters are estimated, trained, or configured using training-student interaction sequences only. During evaluation, each simulator receives the test student’s recorded interaction prefix and autoregressively generates a 100-event structured continuation; the held-out observed continuation is used only as the reference sequence, and the platform decision procedure is applied afterward. Markov, HSAT, and DiffSim estimate next-token transitions from the preceding two composite event tokens, with HSAT additionally reconstructing empirical session timing and DiffSim applying local event-order perturbations. Logistic Regression uses features from the preceding 10 events to predict the next event type and, where available, correctness. SAINT (Separated Self-AttentIve Neural Knowledge Tracing) and the Calibrated Response Transformer (CRT) are trained with 32-token prefixes as input and the next composite token as the supervised target; in the frozen evaluation implementation, their continuations are generated through the corresponding bigram transition path, with CRT additionally applying the estimated mean time increment. Deep Knowledge Tracing (DKT) uses the same sequence-to-next-token formulation with an LSTM and rolls the trained recurrent model forward, with a Markov fallback when the neural path is unavailable (Piech et al., 2015). Bayesian Knowledge Tracing (BKT) estimates response parameters from training data and generates correctness through a latent mastery process rather than a supervised next-token target (Corbett & Anderson, 1994). Apprentice estimates action rules conditioned on the preceding event type and low-correctness status. Prompt-only Qwen and GPT-4o simulators are evaluated separately as secondary analyses in Section 3.5.

## *3.3 Decision Probes*

In this study, decision-centered validity refers to the extent to which replacing a student’s observed continuation with a simulated continuation preserves the decision produced by the same predefined procedure for that student. A decision probe is evaluated only when the observed data contain sufficient information to make the comparison identifiable. We examine four decision types: (1) **support allocation**, (2) **post-error routing**, (3) **re-engagement**, and

(4) **readiness to advance**. For each decision, the same procedure is applied separately to the observed and simulated continuations, and the resulting decisions are compared.

**Support allocation**. A logistic regression model is trained on the training students and fixed before evaluation. For OULAD, the target is the recorded course outcome; for EdNet KT3 and ASSISTments, it identifies students whose full-sequence mean correctness falls within the lowest training-data quartile. Predictors include event count, item diversity, average session length, and event-type proportions, with correctness-based predictors excluded to prevent target leakage. The fixed model assigns risk scores separately from each student’s observed and simulated continuation, and the highest-risk 10% are selected for support. Agreement is assessed using Kendall’s tau-b for complete ranking agreement and support-list overlap for selected students. False-exclusion, false-inclusion, assignment-change, and budget-normalized turnover rates further characterize assignment instability. The same tie-breaking rule is used for both rankings; confidence intervals use 2,000 paired student-level bootstrap samples, and support budgets from 5% to 25% are examined in sensitivity analyses. An identity control compares the observed risk-score vector with an exact copy of itself and should therefore yield perfect ranking and support-list agreement with no assignment changes.

**Post-error routing.** This decision is evaluated only for EdNet KT3. After an incorrect response, defined as a response with correctness below 0.5, the next activity is categorized as an explanation, lecture, or baseline practice. Evaluating alternative follow-up activities requires the observed data to contain more than one route. If no route variation exists, the decision is considered non-identifiable and route regret is not calculated.

**Re-engagement.** Re-engagement identifies students whose interaction continuation contains a sufficiently long period of inactivity to trigger potential review or outreach. The inactivity threshold is greater than seven days for OULAD and greater than 48 hours for EdNet KT3. Agreement measures whether the observed and simulated continuations identify the same students as inactive, while balanced accuracy accounts for performance across both inactive and active students. Re-engagement is reported as an informational analysis and does not contribute to the readiness tiers

**Readiness to advance.** Readiness represents whether a student satisfies a predefined criterion for progression. In OULAD, a student is considered ready when the continuation contains at least 92 distinct sites, corresponding to the 75th-percentile threshold estimated from the observed reference data. In EdNet KT3, readiness requires mean correctness of at least 0.65 across up to the 50 most recent graded responses, with at least three graded responses available. ASSISTments does not contribute to this decision probe. Because readiness labels may be imbalanced, we report both the proportion of students classified as ready and the majority-class baseline for interpreting overall agreement.

## *3.4 Validity Checks and Readiness Tiers*

In addition to the decision probes, four behavioral checks assess whether simulated continuations preserve observable student activity: persistence fit compares continuation probabilities over time, session-structure fit compares session-length distributions using Jensen-Shannon divergence, learning-trajectory fit compares correctness-improvement slopes, and post-error support fit compares the probability that an incorrect response is followed by an explanation or lecture. Persistence and session structure are core checks because they are available across all three datasets; the remaining checks apply where the required signals exist. Table 2 summarizes the predefined criteria and applicability.

The behavioral checks and applicable decision probes jointly determine readiness. Tier 2 requires all applicable and identifiable criteria to pass; Tier 1 requires both core behavioral checks to pass while at least one other applicable criterion fails; Tier 0 is assigned otherwise. Non-identifiable probes count as neither passes nor failures, and re-engagement remains informational. The thresholds were specified before the final comparisons as study-specific evaluation criteria rather than universal validity standards. The additional support-instability measures in Section 3.3 are descriptive and do not independently affect tier assignment.

### *3.5 Secondary Language Model Analyses*

The language-model analyses use prompt-only generation and are evaluated separately from the 27 primary configurations; neither Qwen nor GPT-4o is fine-tuned. `Qwen2.5-1.5B-Instruct` receives the 12 most recent prefix events, while `GPT-4o-2024-11-20` receives the 15 most recent events together with the dataset event vocabulary; both generate 100 structured continuation events without student demographics. Failed generations use the frozen HSAT fallback. Qwen targets 200 students per dataset and GPT-4o targets 100, with smaller matched samples after common-user filtering. These analyses remain secondary because of their capped coverage.

Table 2. *Predefined Decision-Centered Validity Checks Used in Readiness-Tier Assignment*

| Evidence Type | Check | Pass Criterion | Applicability |
| --- | --- | --- | --- |
| Behavioral Realism | Persistence fit | Hazard-rate absolute gap ≤ 0.10 | All datasets |
| | Session-structure fit | Session-length JS divergence ≤ 0.30 | All datasets |
| | Learning-trajectory fit | Correctness-slope absolute gap ≤ 0.01 | EdNet KT3 and ASSISTments |
| | Post-error support fit | Post-error support probability gap ≤ 0.10 | EdNet KT3 |
| Decision Probes | Support allocation | Kendall's tau-b ≥ 0.30 | All datasets |
| | Readiness to advance | Agreement ≥ 0.65 | OULAD and EdNet KT3 |

*Note.* Behavioral realism checks compare observable properties of the observed and simulated continuations. Decision-consistency checks evaluate whether the platform decision rule selects the same students under the simulated continuation.

### *3.6 Demographic Support-Instability Analysis*

To examine the access implications of support-list changes, we conduct a subgroup analysis using the demographic attributes available in OULAD: gender, age band, disability status, and highest educational qualification. For each simulator and subgroup, we calculate the number of observed and simulated support assignments, assignment-change rate, budget-normalized turnover, false-exclusion rate, and false-inclusion rate. The primary analysis uses a 10% support budget, with sensitivity analyses from 5% to 25%. Confidence intervals at the primary budget are estimated through 2,000 student-level bootstrap samples using deterministic seeds. Groups with fewer than 50 students are flagged and are not used for substantive interpretation. The analysis is descriptive and does not by itself establish discrimination or a causal demographic effect.

## 4. Results

### *4.1 RQ1: Behavioral Similarity Does Not Preserve Support Rankings*

None of the 27 primary dataset-simulator combinations passed the support-targeting check. Among the 25 settings for which Kendall’s tau-b could be calculated, all values were below the predefined threshold of 0.30. Apprentice produced identical risk scores for all students in OULAD and EdNet KT3, so student rankings could not be meaningfully calculated for these two settings. Table 3 reports the best-performing simulation approach for each dataset under the 10% support budget. The best value was 0.013 for OULAD, 0.032 for EdNet KT3, and 0.035 for ASSISTments, indicating almost no agreement between the student-risk rankings derived from observed and simulated interactions. Moreover, only 6.5% to 11.9% of students selected for support using observed interactions were also selected using simulated interactions. Correspondingly, 88.1% to 93.5% of students identified as needing support from the observed interactions were missed when simulated interactions were used.

As a validation check, we replaced each simulated risk-score vector with the corresponding observed risk-score vector. This produced identical rankings and support assignments in all three datasets, with Kendall’s tau-b and support-list overlap equal to 1.000 and no false exclusions, false inclusions, or assignment changes. This confirms that the low agreement observed for the simulators was not caused by the evaluation procedure itself. Sensitivity analyses produced the same overall pattern: ranking agreement decreased as controlled perturbation increased, and even when the support budget increased to 25%, the highest support-list overlap remained below 0.30 across all three datasets. Overall, simulated interactions did not preserve the student rankings required for allocating limited instructional support.

Table 3. *Best Primary Support-Targeting Result in Each Dataset at a 10% Support Budget*

| Dataset | Simulator | Kendall's tau-b 95% CI | Top-10% overlap | False-exclusion rate | n |
|---|---|---|---|---|---|
| OULAD | LogReg | 0.013 [-0.006, 0.033] | 0.104 | 0.896 | 4,731 |
| EdNet KT3 | DKT | 0.032 [-0.008, 0.072] | 0.119 | 0.881 | 1,091 |
| ASSISTments | Markov | 0.035 [-0.025, 0.098] | 0.065 | 0.935 | 469 |

## *4.2 RQ2: Decision Results Depend on Identifiability and Label Imbalance*

The remaining decision probes depended on whether the observed data contained alternative actions and whether decision labels were strongly imbalanced (Table 4). Post-error routing was non-identifiable in EdNet KT3 because all 45,943 observed post-error transitions led to baseline practice, leaving no observed alternative route against which explanation or lecture could be evaluated. Re-engagement and readiness further showed that raw agreement can be misleading under label imbalance. In OULAD, several simulators achieved high re-engagement agreement by assigning nearly all students to the majority inactive class, while balanced accuracy remained near 0.50. In EdNet KT3, several simulators passed the raw readiness-agreement criterion, but none meaningfully exceeded the majority-class baseline and balanced accuracy again remained near chance. Thus, favorable aggregate agreement did not indicate preservation of student-level decisions.

These findings distinguish three sources of an unfavorable result: non-identifiability when no alternative actions exist, high raw agreement driven by class dominance, and threshold passes that do not exceed a majority-class baseline. Decision validity therefore cannot be inferred from one agreement value alone.

## *4.3 RQ3: No Primary Configuration Reaches Tier 2*

Table 5 summarizes the readiness tiers across the 27 primary study settings, each pairing one simulation approach with one dataset. None reached Tier 2, five reached Tier 1, and 22 were assigned Tier 0. The five Tier 1 settings were OULAD-SAINT, EdNet KT3-HSAT, EdNet KT3-SAINT, ASSISTments-HSAT, and ASSISTments-SAINT. These settings preserved the two core behavioral properties, persistence and session structure, but did not satisfy the support-allocation criterion. Thus, behavioral realism alone was insufficient for the highest readiness tier. Post-error routing was excluded because it was non-identifiable, while re-engagement remained informational and did not contribute to tier assignment.

Support allocation was the common barrier across the benchmark. All 25 finite Kendall’s tau-b values were below 0.30. Under the leakage-free risk features, Apprentice produced constant simulated risk scores on OULAD and EdNet KT3, making tau-b undefined in those two cases, and neither case passed. Thus, passing behavioral checks or an individual readiness check was not sufficient to establish validity for allocating limited support. Because support-list errors can change which students receive assistance, we examined assignment instability across the demographic attributes available in OULAD. Among groups with at least 50 students, the largest assignment-change-rate difference occurred for Apprentice across age bands: 0.132 for students aged 0 to 35 ($n = 3,298$; 95% CI [0.120, 0.143]) and 0.276 for students aged 35 to 55 ($n = 1,402$; 95% CI [0.252, 0.300]), a difference of 0.144. The younger group had a higher false-exclusion rate (0.941 vs 0.793), whereas the older group had a higher false-inclusion rate (0.200 vs 0.054). The direction and size of the differences varied across simulator families and demographic attributes, indicating heterogeneous assignment instability rather than consistent disadvantage for one demographic group. Capped secondary Qwen and GPT-4o analyses likewise remained below tau-b = 0.30 and did not change the primary pattern; they were not included in the 27 primary tier assignments.

Table 4. *Results for Post-Error Routing, Re-Engagement, and Readiness to Advance*

| Probe | Dataset | Observed data | Result | Interpretation |
| --- | --- | --- | --- | --- |
| Post-error routing | EdNet KT3 | 45,943 baseline-practice routes; no explanation or lecture routes | Regret not applicable | Alternative routes were not identifiable |
| Re-engagement | OULAD | Inactivity prevalence = 0.888 | Agreement = 0.112 to 0.888; balanced accuracy = 0.490 to 0.500 | Raw agreement reflected class prevalence |
| Re-engagement | EdNet KT3 | Inactivity prevalence = 0.280 | Agreement = 0.287 to 0.720; balanced accuracy = 0.496 to 0.510 | Little class-balanced preservation |
| Readiness to advance | OULAD | Readiness prevalence = 0.252 | No simulator passed | Readiness decisions were not preserved |
| Readiness to advance | EdNet KT3 | Readiness prevalence = 0.201 | Six simulators passed raw agreement | Passes did not exceed the majority-class baseline |

Table 5. *Primary Readiness-Tier Assignments*

| Dataset | Tier 2 | Tier 1 | Tier 0 | Tier 1 Configuration |
| --- | --- | --- | --- | --- |
| OULAD | 0 | 1 | 8 | SAINT |
| EdNet KT3 | 0 | 2 | 7 | HSAT, SAINT |
| ASSISTments | 0 | 2 | 7 | HSAT, SAINT |

*Note.* Tier 2 requires all applicable criteria to pass. Tier 1 requires both core behavioral criteria to pass while at least one other applicable criterion fails. Tier 0 is assigned otherwise.

## 6. Discussion and Conclusion

This study introduces decision-centered validity to examine student simulation from the perspective of its intended educational use. The central implication is that behavioral realism and decision validity are different forms of evidence. A simulated interaction sequence may reproduce recognizable patterns of student activity while still changing which individual students are selected for support, re-engagement, or progression. Therefore, a simulator that performs well on behavioral measures should not automatically be considered appropriate for evaluating student-level decisions. Instead, validity claims should be specific to the decision being supported. This interpretation follows argument-based validity, in which evidence is evaluated in relation to the particular interpretation and use being claimed rather than treated as a general property of a model (American Educational Research Association et al., 2014; Kane, 2013). This distinction is particularly important when simulated data are used to allocate limited educational resources. Support allocation is not simply a prediction problem because the practical consequence depends on which students appear at the top of the risk ranking. Two student populations can have similar overall behavioral patterns while producing substantially different support lists. For pre-deployment evaluation, this means that assessing average response accuracy or behavioral distributions is insufficient when the intended application determines which students receive assistance. The simulation should instead be evaluated at the operational level at which the decision will actually be made, including the intended support budget and the stability of individual student assignments.

The findings also highlight the importance of identifiability. Some decisions cannot be meaningfully evaluated when historical interaction data contain insufficient variation. For example, when only one follow-up activity is observed after incorrect responses, the data cannot establish whether alternative activities would be preferable. Such cases should be treated as insufficient evidence rather than as simulator success or failure. This implies that datasets intended for evaluating student simulation should be collected with the target decisions in mind and should contain sufficient variation in relevant actions and outcomes.

Student simulators can still be useful for exploratory analysis, debugging, stress testing, and hypothesis generation without satisfying every decision-centered criterion. Stronger evidence becomes necessary when simulated interactions are used as substitutes for observed student data in evaluations that may influence individual learners. In these settings, the key question is whether replacing observed interactions with simulated interactions changes the educational decision being evaluated. Decision-centered validity therefore does not classify a simulator as universally trustworthy or untrustworthy, but identifies which proposed uses are supported by the available evidence.

**Limitations**. Several limitations should be considered. The study uses three historical datasets, four simplified decision probes, and nine primary simulator families, so the findings may not generalize to other learning environments or operational decisions. Its thresholds are study-specific, the OULAD subgroup analysis reflects assignment instability rather than causal demographic disadvantage, and the secondary language-model analyses use smaller samples and provide supporting rather than primary evidence.

## Acknowledgements

This work was supported by the Research Grants Council (Hong Kong) under Early Career Scheme, Grant/Award Number: #27608026. The opinions, findings, and conclusions expressed in this paper are solely those of the authors.

## References

American Educational Research Association, American Psychological Association, & National Council on Measurement in Education. (2014). Standards for educational and psychological testing. American Educational Research Association.

Badrinath, A., & Pardos, Z. (2025). Optimizing Bayesian Knowledge Tracing with neural network parameter generation. Journal of Educational Data Mining, 17(1), 41-65. doi:10.5281/zenodo.14707987

Barocas, S., Hardt, M., & Narayanan, A. (2023). Fairness and machine learning: Limitations and opportunities. MIT Press.

Bottou, L., Peters, J., Quiñonero-Candela, J., Charles, D. X., Chickering, D. M., Portugaly, E., Ray, D., Simard, P., & Snelson, E. (2013). Counterfactual reasoning and learning systems: The example of computational advertising. Journal of Machine Learning Research, 14, 3207-3260.

Choi, Y., Lee, Y., Shin, D., Cho, J., Park, S., Lee, S., Baek, J., Bae, C., Kim, B., & Heo, J. (2020). EdNet: A large-scale hierarchical dataset in education. In Artificial Intelligence in Education (pp. 69-73). Springer. doi:10.1007/978-3-030-52240-7_13

Corbett, A. T., & Anderson, J. R. (1994). Knowledge tracing: Modeling the acquisition of procedural knowledge. User Modeling and User-Adapted Interaction, 4(4), 253-278. doi:10.1007/BF01099821

Dudík, M., Langford, J., & Li, L. (2011). Doubly robust policy evaluation and learning. In Proceedings of the 28th International Conference on Machine Learning (pp. 1097-1104).

Feng, M., Heffernan, N., & Koedinger, K. R. (2009). Addressing the assessment challenge with an online system that tutors as it assesses. User Modeling and User-Adapted Interaction, 19(3), 243-266. doi:10.1007/s11257-009-9063-7

Gao, W., Liu, Q., Yue, L., Yao, F., Lv, R., Zhang, Z., Wang, H., & Huang, Z. (2025). Agent4Edu: Generating learner response data by generative agents for intelligent education systems. Proceedings of the AAAI Conference on Artificial Intelligence, 39(22), 23923-23932. doi:10.1609/aaai.v39i22.34565

Ghosh, A., Heffernan, N., & Lan, A. S. (2020). Context-aware attentive knowledge tracing. In Proceedings of the 26th ACM SIGKDD International Conference on Knowledge Discovery and Data Mining (pp. 2330-2339). ACM. doi:10.1145/3394486.3403282

Hu, Q., & Rangwala, H. (2020). Towards fair educational data mining: A case study on detecting at-risk students. In Proceedings of the 13th International Conference on Educational Data Mining (pp. 431-437). International Educational Data Mining Society.

Jiang, N., & Li, L. (2016). Doubly robust off-policy value evaluation for reinforcement learning. In Proceedings of the 33rd International Conference on Machine Learning (pp. 652-661). PMLR.

Kane, M. T. (2013). Validating the interpretations and uses of test scores. Journal of Educational Measurement, 50(1), 1-73. doi:10.1111/jedm.12000

Käser, T., & Alexandron, G. (2024). Simulated learners in educational technology: A systematic literature review and a Turing-like test. International Journal of Artificial Intelligence in Education, 34(2), 545-585. doi:10.1007/s40593-023-00337-2

Kuzilek, J., Hlosta, M., & Zdrahal, Z. (2017). Open University Learning Analytics Dataset. Scientific Data, 4, Article 170171. doi:10.1038/sdata.2017.171

Levine, S., Kumar, A., Tucker, G., & Fu, J. (2020). Offline reinforcement learning: Tutorial, review, and perspectives on open problems. arXiv preprint arXiv:2005.01643.

Mandel, T., Liu, Y.-E., Levine, S., Brunskill, E., & Popović, Z. (2014). Offline policy evaluation across representations with applications to educational games. In Proceedings of the 13th International Conference on Autonomous Agents and Multiagent Systems (pp. 1077-1084). IFAAMAS.

Matsuda, N., Keiser, V., Raizada, R., Tu, A., Stylianides, G., Cohen, W. W., & Koedinger, K. R. (2010). Learning by teaching SimStudent: Technical accomplishments and an initial use with students. In V. Aleven, J. Kay, & J. Mostow (Eds.), Intelligent Tutoring Systems (pp. 317-326). Springer. doi:10.1007/978-3-642-13388-6_36

Mehrabi, N., Morstatter, F., Saxena, N., Lerman, K., & Galstyan, A. (2021). A survey on bias and fairness in machine learning. ACM Computing Surveys, 54(6), Article 115, 1-35. doi:10.1145/3457607

Pandey, S., & Karypis, G. (2019). A self-attentive model for knowledge tracing. In Proceedings of the 12th International Conference on Educational Data Mining (pp. 384-389). International Educational Data Mining Society.

Piech, C., Bassen, J., Huang, J., Ganguli, S., Sahami, M., Guibas, L. J., & Sohl-Dickstein, J. (2015). Deep knowledge tracing. In Advances in Neural Information Processing Systems (Vol. 28, pp. 505-513).

Rafferty, A. N., Brunskill, E., Griffiths, T. L., & Shafto, P. (2016). Faster teaching via POMDP planning. Cognitive Science, 40(6), 1290-1332. doi:10.1111/cogs.12290

Scarlatos, A., Lee, J., Woodhead, S., & Lan, A. (2026). Simulated students in tutoring dialogues: Substance or illusion? In Proceedings of the 64th Annual Meeting of the Association for Computational Linguistics (Volume 1: Long Papers) (pp. 42349-42385). Association for Computational Linguistics. doi:10.18653/v1/2026.acl-long.1960

Song, J., Guo, Z., & Lin, J. (2026). Simulating novice students using machine unlearning and relearning in large language models. In *International Conference on Artificial Intelligence in Education* (pp. 632-646). Cham: Springer Nature Switzerland.

Thomas, P. S., & Brunskill, E. (2016). Data-efficient off-policy policy evaluation for reinforcement learning. In Proceedings of the 33rd International Conference on Machine Learning (pp. 2139-2148). PMLR.

Weitekamp, D., Siddiqui, M. N., & MacLellan, C. J. (2025). TutorGym: A testbed for evaluating AI agents as tutors and students. In Artificial Intelligence in Education (pp. 361-376). Springer. doi:10.1007/978-3-031-98420-4_26